\documentclass[amssymb,amsmath,prb,12pt,superscriptaddress]{revtex4-2}

\usepackage{graphicx}
\usepackage{xcolor}
\usepackage{amsfonts}
\usepackage{enumitem}
\usepackage{multirow}
\usepackage{booktabs}
\usepackage{hyperref} 
\usepackage{makecell}

\begin{document}
\title{Orbital localization dependence in full-cell dynamical mean-field theory of an infinite-layer nickelate}
\author{Linqing Peng}
\affiliation{Division of Chemistry and Chemical Engineering, California Institute of Technology, Pasadena, California 91125, USA}
\author{Huanchen Zhai}
\affiliation{Division of Chemistry and Chemical Engineering, California Institute of Technology, Pasadena, California 91125, USA}
\author{Tianyu Zhu}
\email{tianyu.zhu@yale.edu}
\affiliation{Department of Chemistry, Yale University, New Haven, CT, USA 06520} 
\author{Garnet Kin-Lic Chan}
\email{gkc1000@gmail.com}
\affiliation{Division of Chemistry and Chemical Engineering, California Institute of Technology, Pasadena, California 91125, USA}

\begin{abstract}
Dynamical mean-field theory (DMFT) calculations of correlated materials usually start from a downfolded low-energy model, whose construction depends on the choice of localized orbitals. In the infinite-layer nickelates, this choice alone has been found to change the correlation contribution to the quasiparticle mass enhancement by as much as a factor of three. Here, we examine the localization dependence of an \textit{ab initio} full-cell formulation of DMFT, in which the impurity contains all orbitals of the unit cell and interacts through the bare Coulomb interaction, avoiding the construction of a low-energy model. Using four localization schemes for LaNiO$_2$, we find that the correlation contribution to the mass enhancement of the Ni $3d_{x^2-y^2}$-derived band is much reduced, and varies by only 4--11\%. 
A much larger dependence appears when the active space of the impurity solver is too small, and it is largely removed once the active space contains the strongly correlated Ni $3d$ and O $2p$ degrees of freedom.
Our results suggest that much of the localization dependence seen in downfolded DFT+DMFT originates from the truncation of the correlated space. Within a full-cell treatment, this supports the standard chemical choice of a complete active space spanning the valence orbitals involved in bonding, whose adequacy can be checked in practice by monitoring convergence.
\end{abstract}
\maketitle

\section{Introduction}
Since the discovery of superconductivity in doped NdNiO$_2$~\cite{li2019superconductivity}, the infinite-layer nickelates RNiO$_2$ (R = La, Pr, Nd) have attracted much attention as possible analogs of the cuprates~\cite{osada2021nickelate}. Their electronic structure, however, is more complicated than that of the cuprates: in addition to the cuprate-like hybridization between the Ni $3d_{x^2-y^2}$ and O $2p$ orbitals, the rare-earth $5d$ band crosses the Fermi level and self-dopes the NiO$_2$ planes, while the remaining Ni $3d$ orbitals introduce Hund's metal physics~\cite{botana2020similarities,karp2020many,nomura2019formation,hepting2020electronic,wang2020hund}. The relative importance of these effects remains a subject of debate.

Dynamical mean-field theory (DMFT)~\cite{georges1992hubbard,georges1996dynamical,kotliar2001cellular,maier2005quantum,hettler2000dynamical,lichtenstein2000antiferromagnetism} is a common starting point for describing such physics. In most applications, one first downfolds the material to a low-energy model by choosing a small set of correlated orbitals (e.g.\ the Ni $e_g$ orbitals) whose interactions are described by screened parameters such as the Hubbard $U$ and Hund's $J$, together with a double-counting correction to remove contributions already present in density functional theory (DFT). Uncertainties then arise from each of these steps: from the choice and construction of the correlated orbitals~\cite{karp_dependence_2021}, from the derivation of the screened interactions~\cite{chang2024downfolding,aryasetiawan2004frequency}, and from the double counting~\cite{haule2015exact,higashi2021core}. In the nickelates, these uncertainties are large on the scale of the correlation effects of interest. For example, DMFT estimates of the quasiparticle weight $Z$ of the Ni $3d_{x^2-y^2}$ orbital in undoped infinite-layer nickelates range from 0.13~\cite{karp_dependence_2021} to 0.36~\cite{wang2020hund}. A careful study by Karp \textit{et al.}~\cite{karp_dependence_2021} further showed that the mass enhancement, $m^*/m$, changes by about a factor of two when the only change is the scheme used to localize the correlated orbitals.

In an exact treatment, the mass enhancement cannot depend on the choice of orbital basis. The localization dependence thus reflects the approximations that accompany the choice of basis, chiefly the truncation of the correlated space and of the interaction to a low-energy model. This raises the question of how much of the dependence remains if no such truncation is made. The \textit{ab initio} full-cell formulation of DMFT~\cite{zhu2019efficient,zhu2021ab} provides a setting to study this. There, the impurity contains all orbitals of the unit cell, including high-lying virtual orbitals, and interacts through the bare Coulomb interaction. For a sufficiently large cell, changing the localization then amounts (largely) to a rotation of the impurity basis, and no fitted interaction parameters or DFT double counting are required. This strategy recently allowed us to describe the quantitative behavior of the Kondo temperatures of $3d$ impurities in bulk copper without using low-energy models~\cite{zhu2025kondo}. In practice, however, the full-cell impurity problem is often too large to be solved entirely with the most accurate many-body solvers, and different parts of the Hilbert space are treated with different accuracy through an active-space formulation. The localization dependence then re-enters through this truncation. The relative merits of the standard DFT+DMFT approach versus a full-cell approach with respect to localization dependence are thus difficult to judge a priori.

In this work, we use the infinite-layer nickelate LaNiO$_2$ as a test case. It is a close relative of NdNiO$_2$, for which the localization dependence of downfolded DMFT has been carefully documented~\cite{karp_dependence_2021}. We study the extent to which full-cell DMFT, as carried out in practical calculations, can remove the localization dependence seen in the downfolded calculations.  We carry out full-cell $GW$+DMFT calculations with a density matrix renormalization group (DMRG)~\cite{white1992density} active-space solver, using four localization schemes: maximally localized Wannier functions (MLWF)~\cite{marzari1997maximally,souza2001maximally}, selectively localized Wannier functions (SLWF)~\cite{wang2014selectively}, intrinsic atomic orbitals (IAO)~\cite{knizia2013intrinsic}, and meta-L\"owdin orbitals~\cite{sun2014exact,sun2026python}. We find that, although these schemes produce noticeably different Ni $3d$ orbitals and assign different orbital character to the bands near the Fermi level, the correlation contribution to the mass enhancement of the Ni $3d_{x^2-y^2}$-derived band varies by 4--11\% across the four schemes when the active space spans the valence orbitals involved in bonding, 
as in the standard chemical choice of a complete active space.  With a smaller active space, the localization dependence reappears. Thus, the active-space truncation should be monitored as a convergence parameter in the calculations, as is already standard procedure in full-cell DMFT.

\section{Methods}
\subsection{Downfolded and full-cell DMFT} \label{sec:dmft}
The central quantity is the lattice Green's function
\begin{equation}
    \mathbf{G}(\mathbf{k}, \omega) = [(\mu + \omega)\mathbf{I} - \mathbf{h}(\mathbf{k}) - \mathbf{\Sigma}(\mathbf{k}, \omega)]^{-1},
\end{equation}
where $\mathbf{h}(\mathbf{k})$ is the one-particle Hamiltonian, $\mu$ is the chemical potential, and $\mathbf{\Sigma}(\mathbf{k}, \omega)$ is the self-energy. DMFT approximates the self-energy by that of an impurity, i.e.\ a chosen region of the lattice,
\begin{equation} \label{eq:dmft_approx}
    \mathbf{\Sigma}(\mathbf{k}, \omega) \approx \mathbf{\Sigma}_\mathrm{imp}(\omega).
\end{equation}
 The impurity self-energy is obtained from $\mathbf{g}_\mathrm{imp}$, the impurity block of the interacting Green's function of an embedding problem, in which the impurity is coupled to the rest of the lattice through the hybridization
\begin{equation} \label{eq:hyb}
    \mathbf{\Delta}(\omega) = (\mu + \omega)\mathbf{I} - \mathbf{h}_\mathrm{imp} - \mathbf{\Sigma}_\mathrm{imp}(\omega) - \mathbf{G}^{-1}_\mathrm{imp}(\omega),
\end{equation}
as $\mathbf{\Sigma}_\mathrm{imp}(\omega) = (\mu + \omega)\mathbf{I} - \mathbf{h}_\mathrm{imp} - \mathbf{\Delta}(\omega) - \mathbf{g}_\mathrm{imp}^{-1}(\omega)$. Here $\mathbf{h}_\mathrm{imp}$ is the impurity one-particle Hamiltonian and $\mathbf{G}_\mathrm{imp}(\omega)$ is the lattice Green's function projected onto the impurity. Starting from DFT (in DFT+DMFT) or $GW$ (in $GW$+DMFT), these equations are in principle iterated until $\mathbf{G}_\mathrm{imp} = \mathbf{g}_\mathrm{imp}$.

In downfolded DMFT, the impurity consists of a few correlated orbitals per cell. The interactions are also downfolded, and the interaction parameters must account for screening by the electrons that are left out. Three approximations are then tied to the choice of localization. First, the correlated orbitals span a localization-dependent subspace, so that different localizations place different parts of the lattice correlation within the impurity. Second, the screened interaction parameters, which are either obtained by a first-principles downfolding such as the constrained random phase approximation (cRPA) or fitted to experiment~\cite{chang2024downfolding}, and the meaning of a model interaction $\sum_{ijkl} H^\mathrm{int}_{ijkl}\, a^\dagger_i a^\dagger_k a_l a_j$, both depend on the orbitals $i,j,k,l$. Third, the double counting of the interaction and its correction depend on the definition of the correlated subspace.

In full-cell DMFT~\cite{zhu2019efficient,zhu2021ab}, the impurity instead contains all local orbitals of the computational cell (which may span multiple structural unit cells), including the core, valence, and high-lying virtual atomic orbitals, with the latter primarily responsible for the local screening. The interaction is the bare Coulomb interaction of the impurity, since the screening is generated by the impurity solution itself. Non-local correlation can be added through treatments such as $GW$ theory, for which exact double-counting corrections can be applied. In principle, as the procedure becomes exact for a large enough cell, the results also become independent of the localization. In practice, however, a dependence on localization can still enter (even in a large cell) because the full-cell problem is not solved exactly. In our implementation, there are two places where localization dependence can enter:  through the restriction of the hybridization to the valence orbitals and its discretization into bath orbitals, and through the active space of the impurity solver (both described below).

\subsection{Full-cell $GW$+DMFT and impurity solver}
We use the full-cell $GW$+DMFT scheme of Ref.~\cite{zhu2021ab}, starting from a one-shot $GW$ ($G_0W_0$) self-energy of the lattice, $\mathbf{\Sigma}^{GW}(\mathbf{k}, \omega)$. To avoid double counting, the $G_0W_0$ self-energy computed within the impurity,
\begin{equation} \label{eq:sigma_dc}
    [\mathbf{\Sigma}_\mathrm{local}^{GW}(i\omega)]_{ij} = - \frac{1}{2\pi} \sum_{kl} \int_{-\infty}^{\infty} d\omega' [\mathbf{G}_0^\mathrm{imp}(i\omega - i\omega')]_{kl}\, [\mathbf{W}_0^\mathrm{imp}(i\omega')]_{ik,lj},
\end{equation}
is removed when the impurity self-energy is added,
\begin{equation}
    \mathbf{\Sigma}(\mathbf{k},\omega) = \mathbf{\Sigma}^{GW}(\mathbf{k}, \omega) + \mathbf{\Sigma}_\mathrm{imp}(\omega) - \mathbf{\Sigma}_\mathrm{local}^{GW}(\omega).
\end{equation}
Here $\mathbf{G}_0^\mathrm{imp}$ is the local density approximation (LDA) Green's function projected onto the impurity, and $\mathbf{W}_0^\mathrm{imp}$ is the screened interaction computed from it with the impurity electron repulsion integrals $(ik|lj)$ (in practice through their Cholesky decomposition), and Eq.~\eqref{eq:sigma_dc} is analytically continued to the real axis. The impurity one-particle Hamiltonian is the Fock matrix built from the LDA density matrix with the impurity Coulomb and exchange contributions removed, $[\mathbf{h}_\mathrm{imp}]_{ij} = [\mathbf{F}_\mathrm{imp}]_{ij} - \sum_{kl\in \mathrm{imp}} [\mathbf{D}_\mathrm{imp}]_{kl}[(ij|kl) - \frac{1}{2} (ik|jl)]$, where $\mathbf{D}_\mathrm{imp}$ is the impurity block of the LDA density matrix.

We restrict the hybridization to the valence impurity orbitals and discretize it on the real frequency axis into bath orbitals with energies $\{\epsilon_x\}$ and couplings $\{V_{i(xp)}\}$, using a least-squares fit at a broadening $\eta = 0.02$~Ha. This gives the embedding Hamiltonian
\begin{equation}
    \hat{H}_\mathrm{emb} = \hat{H}_\mathrm{imp} + \sum_{x}^{N_\epsilon} \sum_p^{N_o}\left[ \epsilon_x a^\dagger_{(xp)} a_{(xp)} + \sum_i V_{i(xp)}(a^\dagger_i a_{(xp)} + a^\dagger_{(xp)}a_i) \right],
\end{equation}
where $N_\epsilon$ is the number of bath energies and $N_o$ the number of bath orbitals per energy. Since the embedding problem is too large to solve with DMRG directly, we treat it at two levels of theory~\cite{laughon2022periodic,zhu2025kondo}. We first treat the full embedding space at the $G_0W_0$ level. From the linearized $G_0W_0$ density matrix, we construct natural orbitals separately in the occupied and virtual spaces, and take those with the most fractional occupations as the active space. We also tested a two-stage active-space selection procedure~\cite{zhu2025kondo}, first performing ground-state DMRG in a larger active space selected as above, then using the resulting ground-state DMRG density matrix to derive a smaller active space for dynamical DMRG. We refer to this active space as the ``DMRG-derived'' space below. Dynamical DMRG calculations within the active space then give a self-energy correction $\mathbf{\Sigma}^\mathrm{DMRG}_\mathrm{AS}(\omega) = \mathbf{g}_{GW,\mathrm{AS}}^{-1} - \mathbf{g}_\mathrm{DMRG,AS}^{-1}$, which is combined with the $G_0W_0$ Green's function of the full embedding space through
\begin{equation} \label{eq:sigma_embed}
    \mathbf{g}_\mathrm{emb}(\omega) = \left[\mathbf{g}^{GW}_\mathrm{emb}(\omega)^{-1} - U\mathbf{\Sigma}^\mathrm{DMRG}_\mathrm{AS}(\omega)U^\dagger\right]^{-1},
\end{equation}
where $U$ maps the active space into the embedding space. All embedding Green's functions are computed directly on the real axis.

\subsection{Localization schemes} \label{sec:loc}
We define the impurity orbitals using four localization schemes, described in more detail in Appendix~\ref{app:loc}. In the meta-L\"owdin scheme, the atomic orbitals are partitioned into core, valence, and virtual subspaces using a reference atomic natural orbital basis, and symmetrically orthogonalized within each subspace. In the IAO scheme~\cite{cui2020efficient}, the core and valence orbitals are intrinsic atomic orbitals~\cite{knizia2013intrinsic}, and the remaining virtual space is spanned by projected atomic orbitals (PAOs)~\cite{boughton1993comparison}. In the two Wannier schemes, we follow Ref.~\cite{karp_dependence_2021} as closely as possible, and Wannierize twelve bands (disentanglement window $-8.8$ to $5.8$~eV, frozen window $-8.8$ to $0.6$~eV) into five Ni $3d$, six O $2p$ (three on each oxygen atom), and one La $5d$ orbitals. MLWF minimizes the spread of all twelve orbitals, while SLWF minimizes only that of the five Ni $3d$ orbitals; in both cases, the remaining space is again spanned by PAOs. In all schemes, the 12 core orbitals (Ni $1s$--$3p$, O $1s$, and La $5s$) are frozen at their mean-field occupancy and represented by their core (Coulomb and Hartree--Fock exchange) contribution to the Fock operator in the high-level calculations.

\subsection{Computational details} \label{sec:details}
We used the cc-pVDZ basis~\cite{dunning1989gaussian,balabanov2005systematically} for Ni and O, and the DZV-MOLOPT-GTH-LnPP1 basis with the GTH pseudopotential~\cite{lu2019norm} for La. We performed the LDA calculation on a $4\times 4\times 4$ $\mathbf{k}$-mesh with a smearing of $0.005$~Ha using the PySCF package~\cite{sun2026python}, and the subsequent $G_0W_0$ calculation~\cite{zhu2021all} with 400 Gauss--Legendre imaginary frequencies and a broadening of 0.1~eV, followed by analytic continuation. To approach the thermodynamic limit of the hybridization, we interpolated $\mathbf{F}(\mathbf{k})$ and $\mathbf{\Sigma}^{GW}(\mathbf{k}, \omega)$ to a $16\times 16\times 16$ mesh before projecting onto the impurity. The localizations were also carried out on this mesh, yielding 85 impurity orbitals (excluding core orbitals). For MLWF and SLWF, we used Wannier90~\cite{pizzi2020wannier90} to create Wannier orbitals. We discretized the hybridization with 17 bath energies within $E_\mathrm{F} \pm 0.3$~Ha. The DMRG calculations were carried out using the Block2 package~\cite{zhai2023block2} and used bond dimensions of up to 3000 for the ground state and 1500 for the dynamical calculations. All DMFT calculations were performed with the fcdmft package~\cite{zhu2021ab, zhu2019efficient,zhu2019coupled} using a broadening of 0.1~eV and were single-shot, i.e.\ without DMFT self-consistency.

Some settings were adapted to each localization scheme, and we list them here. Because the bath fit is sensitive to the number of bath orbitals, we started from about 10 bath orbitals per bath energy and adjusted this number until full-cell $GW$+DMFT with a $G_0W_0$ impurity solver reproduced the impurity-orbital self-energies of the bulk $G_0W_0$ calculation. This gave 10, 10, 8, and 14 bath orbitals per bath energy for MLWF, SLWF, IAO, and meta-L\"owdin, respectively. For IAO, the active-space natural orbitals were obtained from coupled cluster singles and doubles (CCSD) rather than $G_0W_0$, as the latter gives unphysical occupation numbers greater than 2 in this basis. Eq.~\ref{eq:sigma_embed} still uses the $G_0W_0$ Green's function of the full embedding space $\mathbf{g}^{GW}_\mathrm{emb}(\omega)$; CCSD was only used to determine the active space. The 10-orbital active spaces contained 10 electrons in all cases. The 16-orbital active spaces contained 8 occupied and 8 virtual orbitals (16 electrons), except for meta-L\"owdin, where the eighth and ninth occupied natural orbitals had similar occupations, and we therefore included 9 occupied and 7 virtual orbitals (18 electrons). Similarly, the 24-orbital active space contained 12 occupied and 12 virtual orbitals (24 electrons) for SLWF, while for MLWF, the similar occupations of the twelfth and thirteenth occupied orbitals led us to include 13 occupied natural orbitals and 11 virtual orbitals (26 electrons). The ``DMRG-derived'' 10-orbital active spaces were derived from the DMRG density matrix of the 16-orbital active space and contained 10 electrons in all cases. 

\section{Results} \label{sec:results}
\subsection{Localized orbitals from the four schemes} \label{sec:result_LO}
\begin{figure}[htb!]
    \centering
    \includegraphics[width=0.5\columnwidth]{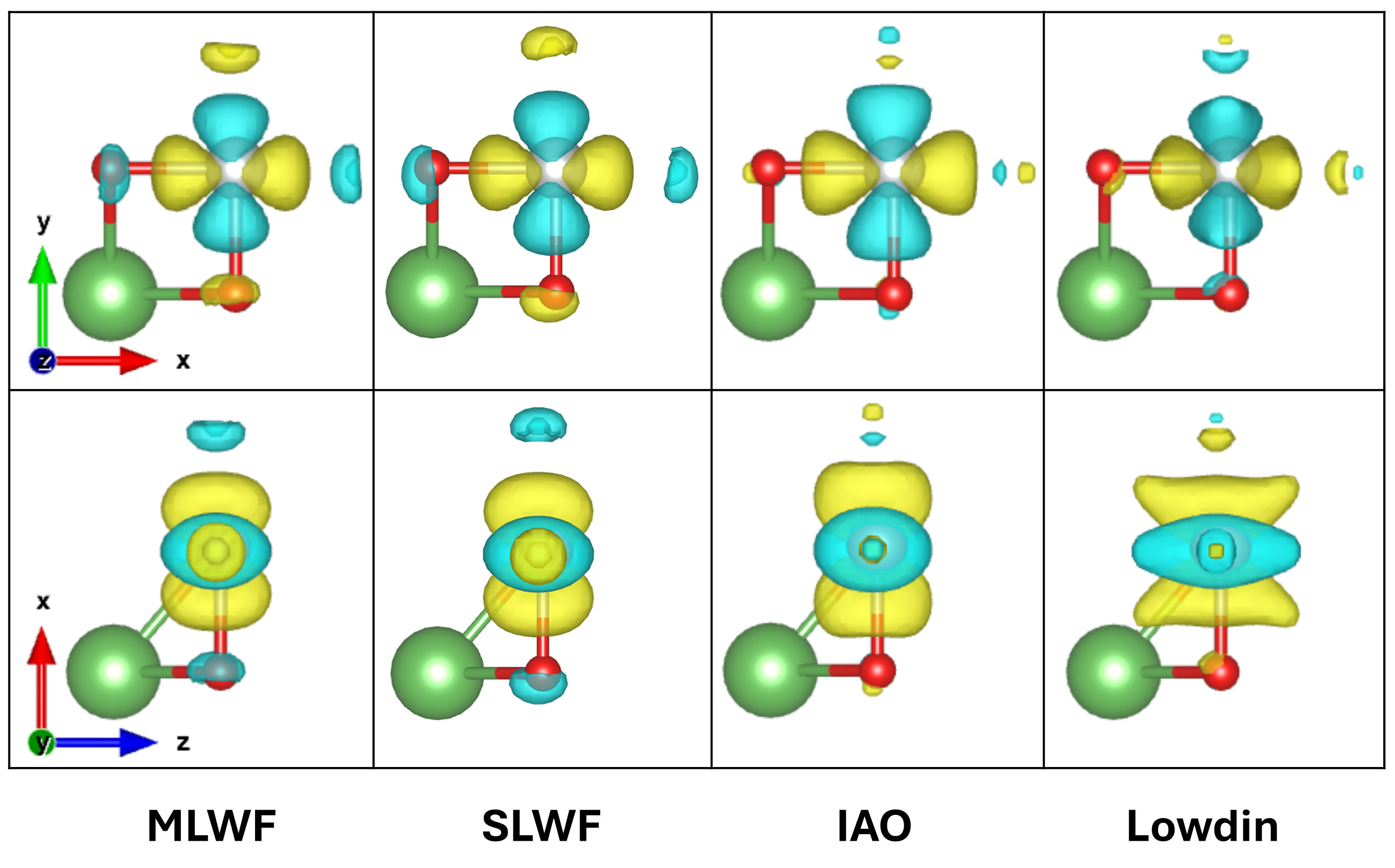}
    \caption{The Ni $3d_{x^2-y^2}$ orbital obtained from the four localization schemes.}
    \label{fig:LO}
\end{figure}

\begin{figure}[htb!]
    \centering
    \includegraphics[width=\columnwidth]{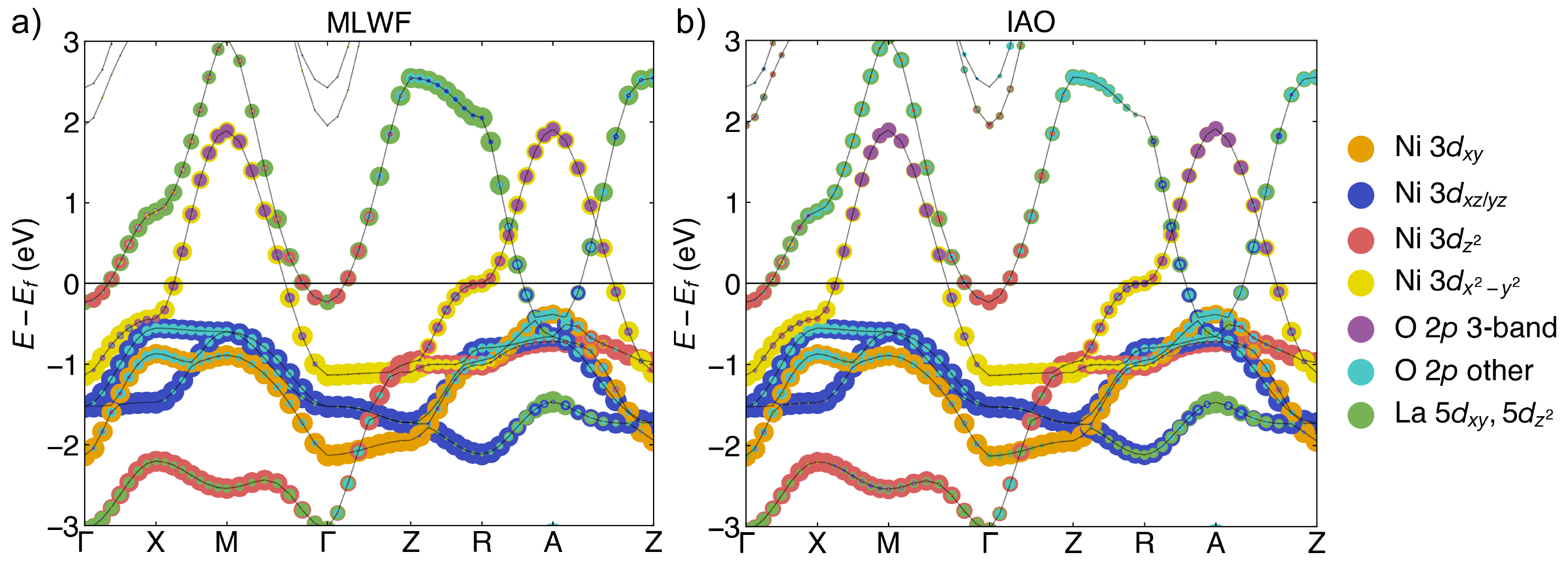} 
    \caption{Orbital character of the DFT bands, with the localized orbitals defined by (a) MLWF and (b) IAO. The radius of each circle is proportional to $|C_{pi}(\mathbf{k})|^2$, the weight of the $i$th localized valence orbital in the $p$th band at $\mathbf{k}$.}
    \label{fig:LAO_band}
\end{figure}

We first verify that the four schemes produce noticeably different orbitals. As shown in Fig.~\ref{fig:LO}, the meta-L\"owdin Ni $3d_{x^2-y^2}$ orbital is the most extended along the $z$ axis, while the IAO and meta-L\"owdin orbitals carry less O character than the two Wannier functions, which are the most similar pair. The schemes also assign different orbital character to the DFT bands (Fig.~\ref{fig:LAO_band}). For example, at the R point, MLWF assigns the Ni $3d_{x^2-y^2}$-derived band near $E_\mathrm{F}$ 69\% Ni $3d_{x^2-y^2}$, 15\% Ni $3d_{z^2}$, and 17\% O $2p$ character, whereas IAO assigns 50\%, 10\%, and 8\%, respectively, with most of the remaining weight on the Ni $4s$ (10\%) and O $2s$ (9\%) orbitals that are not included as separate orbitals in the Wannierization. The next higher band differs qualitatively, being classified as valence (mainly La $5d$) in MLWF, but as purely virtual (mainly Ni $4p_z$, $5p_z$, and La $4f$) in IAO.
Consequently, a downfolded model constructed from either set of valence orbitals, even one enlarged to include the La $5d$ orbital, would describe a different correlated space.
The remaining bands and the MLWF composition agree well with the literature~\cite{sakakibara2020model,lane2023competing,si2020topotactic}. 

 In contrast, the core orbitals are nearly the same in all four schemes. In MLWF and SLWF, they are the 12 lowest bands, which are separated from the valence bands and thus unambiguously defined, and the IAO and meta-L\"owdin core orbitals lie (mostly) within the same space. Freezing the core thus leaves the correlated impurity space essentially unchanged across the schemes.

We note that the DZV-MOLOPT-GTH-LnPP1 Gaussian basis for La has only a single $4f$ shell, which gives little flexibility in describing the $4f$ states; consequently, the La $4f$ bands lie near 6~eV rather than the usually reported 3~eV~\cite{lee2004infinite}, and our bands near 3~eV therefore closely resemble those of a $4f$-in-core treatment~\cite{lechermann2022assessing}, as was also used in the NdNiO$_2$ study of Ref.~\cite{karp_dependence_2021}. This allows for a meaningful qualitative comparison between our LaNiO$_2$ results and the NdNiO$_2$ results in Ref.~\cite{karp_dependence_2021}, which we turn to next.

\subsection{Localization dependence of the mass enhancement} \label{sec:result_Z}
\begin{figure}[htb!]
    \centering
    \includegraphics[width=\columnwidth]{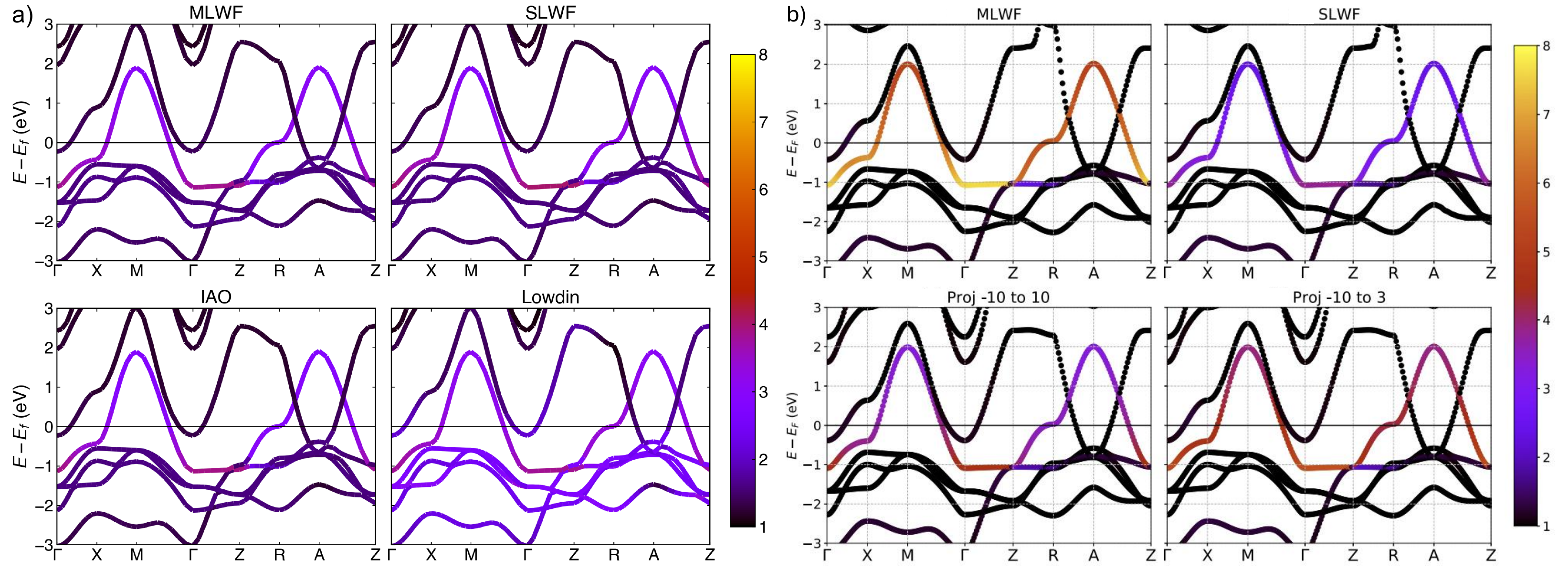} 
    \caption{Band-basis mass enhancement $m^*/m$ from (a) full-cell $GW$+DMFT of LaNiO$_2$ (this work) using 16-orbital active spaces, shown on the DFT bands, and (b) downfolded DFT+DMFT of NdNiO$_2$ from Ref.~\cite{karp_dependence_2021}, using a two-band Kanamori Hamiltonian with $U=7$~eV and $J=0.7$~eV and orbitals from MLWF, SLWF, and projection onto atomic orbitals~\cite{anisimov2005full,amadon2008plane,aichhorn2009dynamical} in windows of $-10$ to $10$~eV and $-10$ to $3$~eV. In (b), the MLWF and SLWF results are shown on the Wannier bands and the projector results on the DFT bands. Panel (b) is reproduced from Ref.~\cite{karp_dependence_2021} with permission of the American Physical Society.}
    \label{fig:Z}
\end{figure}

We measure the strength of correlation through the inverse quasiparticle weight $ Z_p^{-1}(\mathbf{k}) \approx m^*/m$, which we refer to below as the mass enhancement,  with
\begin{equation}
    Z_p^{-1}(\mathbf{k})=1 - \left. \frac{\partial \operatorname{Re}\Sigma_{pp}(\mathbf{k},\omega)}{\partial \omega} \right|_{\omega=0},
\end{equation}
where $\Sigma_{pp}(\mathbf{k},\omega)$ is the diagonal element of the lattice self-energy for DFT band $p$. The DFT band basis is common to all of the calculations and thus allows a direct comparison across localizations. The results are shown in Fig.~\ref{fig:Z}a, and Fig.~\ref{fig:Z}b reproduces the downfolded DMFT results of Ref.~\cite{karp_dependence_2021}. The NdNiO$_2$ band structure of Ref.~\cite{karp_dependence_2021} is very similar to our LaNiO$_2$ band structure~\cite{sakakibara2020model}.

In the downfolded DFT+DMFT calculations, the mass enhancement along the Ni $3d_{x^2-y^2}$-derived band approaches 8 at some $\mathbf{k}$-points when MLWF are used, but remains below about 4 with SLWF. 
In the full-cell $GW$+DMFT calculations (Fig.~\ref{fig:Z}a), we find instead that the four schemes give nearly the same mass enhancement along this band. The occupied Ni $3d$-derived bands show a somewhat larger variation for the meta-L\"owdin orbitals, which we attribute to the incompleteness of the active space, as discussed in Sec.~\ref{sec:AS}. 

\begin{table}[htb!]
  \centering
  \begin{tabular}{lcccccc}
    \midrule \midrule
    &\multicolumn{6}{c}{$m^*/m$ at $X$} \\
    \cline{2-7}
        & $G_0W_0$ & \makecell{Full-cell\\DMFT (10o)} & \makecell{Full-cell DMFT\\(DMRG-derived 10o)} & \makecell{Full-cell\\DMFT (16o)} & \makecell{Full-cell\\DMFT (24o)} & \makecell{Downfolded\\DMFT~\cite{karp_dependence_2021}}  \\
    \midrule
    MLWF          & \multirow{4}{*}{1.82} & 11.10 & 4.26 & 3.49 & 3.47 & 6.7 \\
    SLWF          &                       & 15.56 & 4.29 & 3.60 & 3.54 & 3.3 \\
    IAO           &                       & 2.30  & 3.63 & 3.40 & -- & -- \\
    Meta-L\"owdin &                       & 3.23  & 3.70 & 3.50 & -- & -- \\
    \midrule \midrule
    \end{tabular}
    \caption{Mass enhancement of the Ni $3d_{x^2-y^2}$-derived band at $X$ in LaNiO$_2$, from lattice $G_0W_0$ and from full-cell $GW$+DMFT with 10-, DMRG-derived 10-, 16-, and 24-orbital active spaces. To illustrate the range of variation reported in the literature, we also show results from downfolded DFT+DMFT~\cite{karp_dependence_2021} for NdNiO$_2$.  
    }
  \label{table:Z}
\end{table}

For a more quantitative comparison, we report the mass enhancement at the $X$ point in Table~\ref{table:Z}. With a 16-orbital active space, we find that the correlation contribution \mbox{$m^*/m-1$} lies between 2.40 (IAO) and 2.60 (SLWF), a variation of about 8\%. The MLWF and SLWF results, which are the two schemes common to both studies, differ by only 4\%. In the downfolded calculations with the same $U$ and $J$ for both localizations, $m^*/m-1$ of the Ni $3d_{x^2-y^2}$-derived band at the $X$ point from MLWF is instead 2.5 times that from SLWF, and with localization-specific cRPA parameters the ratio of the Ni $3d_{x^2-y^2}$ orbital $m^*/m-1$ becomes almost 3. The relative variation between MLWF and SLWF is thus much smaller in the full-cell calculations. Furthermore, the variation along the Ni $3d_{x^2-y^2}$-derived band remains similarly small at all $\mathbf{k}$-points plotted, with pairwise relative root-mean-square differences in the correlation contribution ranging from 4\% (for MLWF versus SLWF) to 11\% (for IAO versus meta-L\"owdin).

In comparing with Ref.~\cite{karp_dependence_2021}, it should be kept in mind that the full-cell calculations differ from the downfolded ones not only in the absence of downfolding and in the definition of the impurity, but also in other respects, such as the use of a $GW$ baseline. From the results above alone, we cannot disentangle these contributions to the reduced localization dependence of full-cell DMFT. In Sec.~\ref{sec:AS}, we use the dependence on the active-space size to examine the role of the $GW$ baseline.

\subsection{Role of $GW$ and the active-space truncation} \label{sec:AS}
\begin{figure}[htb!]
    \centering
    \includegraphics[width=0.5\columnwidth]{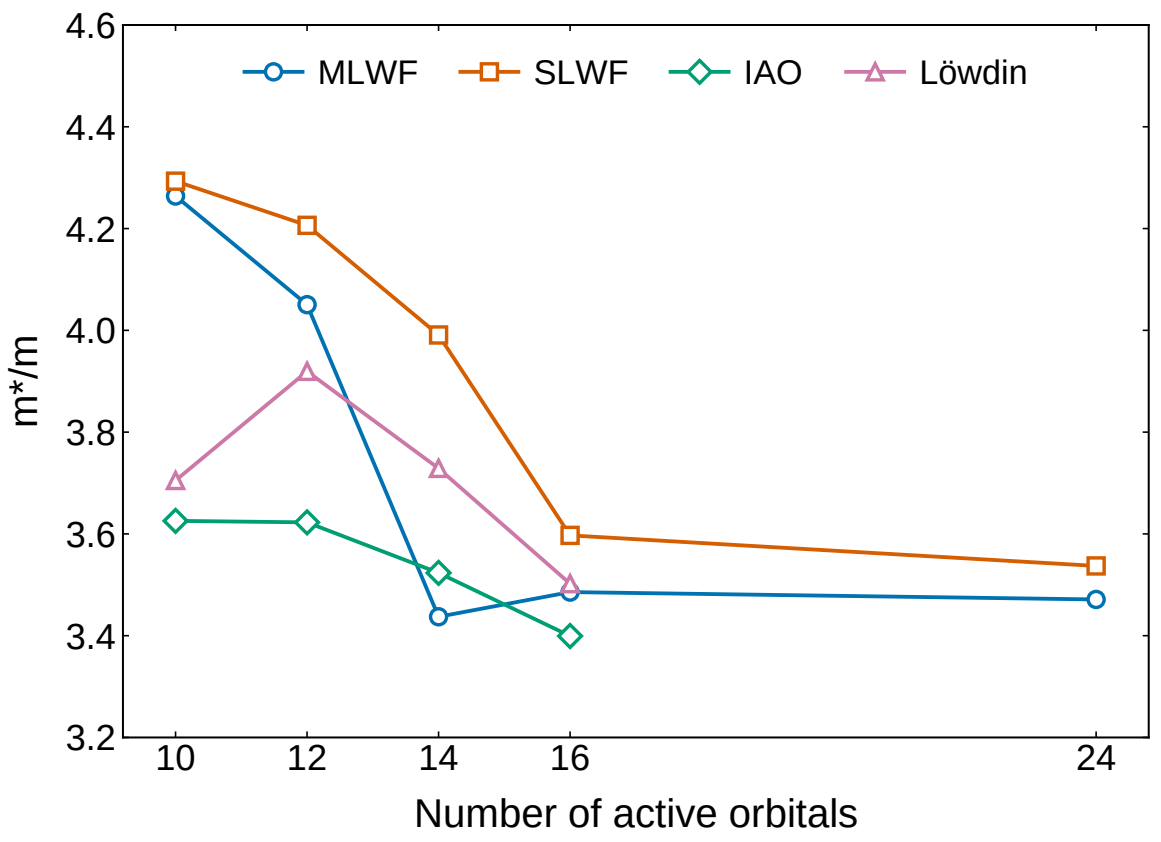}
    \caption{Mass enhancement of the Ni $3d_{x^2-y^2}$-derived band at $X$ as a function of active space size, calculated using full-cell $GW+$DMFT with four different localization schemes. The 16- and 24-orbital active spaces are constructed directly from the $G_0W_0$ density matrix (or CCSD density matrix for IAO calculations) while the 10-, 12-, and 14-orbital active spaces are constructed from the DMRG density matrix within a 16-orbital active space using the two-stage procedure.} 
    \label{fig:X_active_space}
\end{figure}

\begin{figure}[htb!]
    \centering
    \includegraphics[width=\columnwidth]{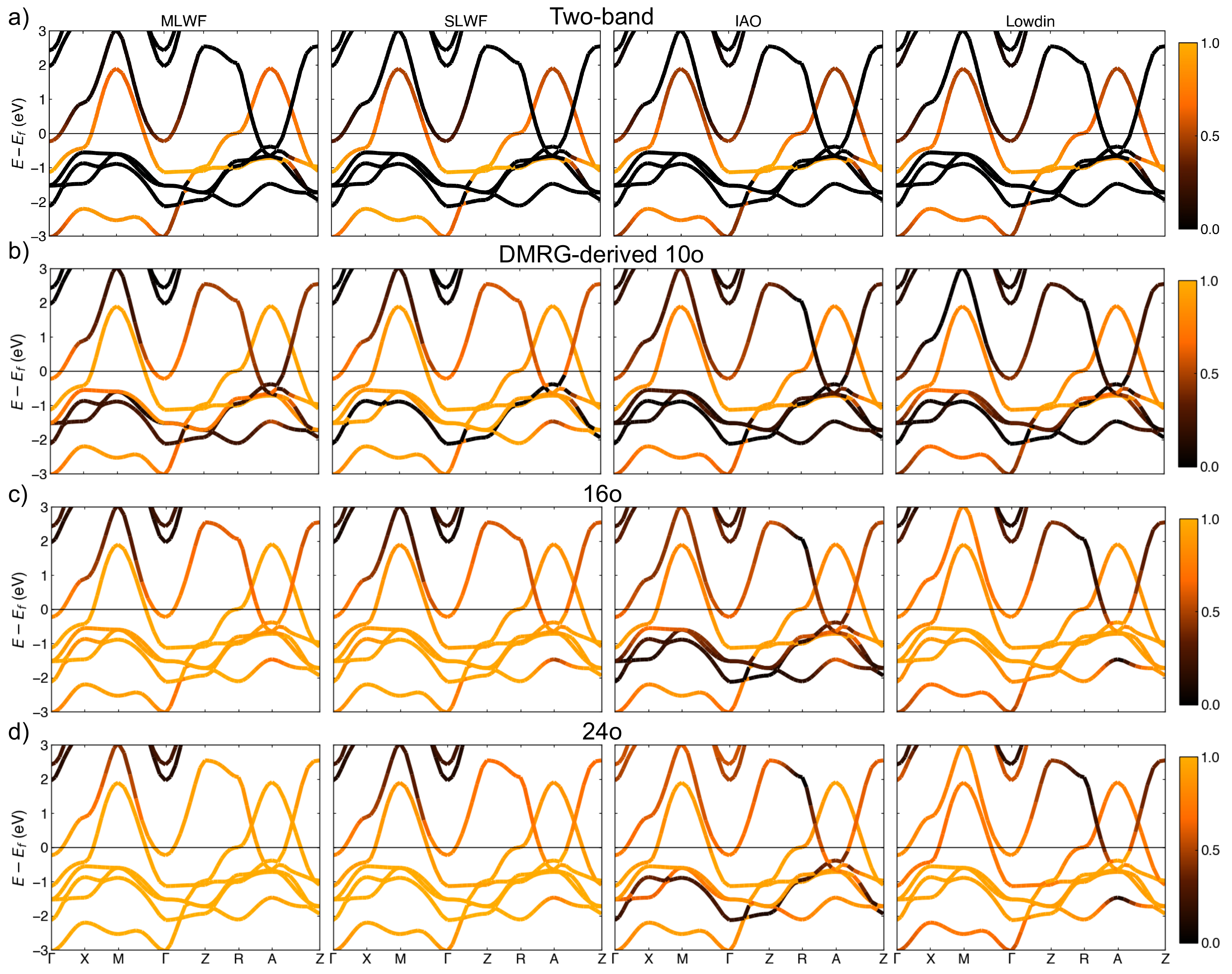}
    \caption{Weight of each DFT band in (a) the two-band ($3d_{x^2-y^2}$, $3d_{z^2}$) correlated space of downfolded DMFT, and in the (b) DMRG-derived 10-, (c) 16-, and (d) 24-orbital active spaces of full-cell DMFT, for each localization scheme. The weight of band $p$ at $\mathbf{k}$ is $\sum_i |C_{pi}(\mathbf{k})|^2$, where $C_{pi}(\mathbf{k})$ is the transformation from the DFT bands to the localized orbitals of the two-band model (a) or to the active-space natural orbitals (b--d). The 24-orbital mass enhancements were computed only for MLWF and SLWF.}
    \label{fig:active_space}
\end{figure}

In our implementation of the full-cell treatment, the setup of the impurity problem is slightly different for each localization, notably in the bath discretization. These differences can in turn change the active space, which allows a dependence on localization to re-enter. We now briefly examine how the localization dependence varies with the active-space size in the full-cell DMFT impurity problem. In particular, we can expect a dependence on localization to emerge whenever the active space is too small to contain all of the orbitals that require a beyond-$G_0W_0$ treatment.

This is what we observe in Table~\ref{table:Z}. With a 10-orbital active space constructed directly from the $G_0W_0$ (or CCSD for IAO) density matrix, the mass enhancement at $X$ ranges from 2.30 (IAO) to 15.56 (SLWF). The large, unphysical mass enhancement in the MLWF and SLWF calculations arises primarily because the 10-orbital active space derived from the approximate $G_0W_0$ density matrix excludes an important virtual orbital, leading to an incorrect charge configuration (see Appendix~\ref{app_Nelec}). 
Selecting the 10-orbital space from the ground-state DMRG density matrix of the corresponding 16-orbital calculation recovers a large fraction of that virtual orbital, restores the correct charge configuration, and substantially improves these mass enhancements (``DMRG-derived 10o'' in Table~\ref{table:Z}). 

The remaining localization dependence can be systematically reduced by enlarging the active space. As the active space derived from the 16-orbital DMRG density matrix is enlarged from 10 to 12 and 14 orbitals, and eventually to the full 16-orbital space (Fig.~\ref{fig:X_active_space}), the spread in the mass enhancement gradually decreases until near quantitative agreement is reached in the 16-orbital active space.
MLWF and SLWF calculations with a 24-orbital active space further confirm this agreement.
This also sheds some light on the role of the $GW$ baseline: the directly selected 10-orbital calculations share the $G_0W_0$ starting point of the 16-orbital ones but are much more sensitive to localization, and thus the $G_0W_0$ starting point does not by itself remove the localization dependence. (Lattice $G_0W_0$ alone gives $m^*/m = 1.82$ at $X$, so most of the mass enhancement beyond DFT (unity) arises from the impurity self-energy.)

The origin of this behavior can instead be seen in Fig.~\ref{fig:active_space}, which shows the fraction of each DFT band contained in the correlated space. The two-band space of downfolded DMFT (Fig.~\ref{fig:active_space}a) omits a large part of the Ni $3d$- and O $2p$-derived bands, and contains different fractions of the Ni $3d_{x^2-y^2}$-, Ni $3d_{z^2}$-, and La $5d_{z^2}$-derived bands for different localizations. The DMRG-derived 10-orbital active space (Fig.~\ref{fig:active_space}b), which contains both impurity and bath orbitals, has a similar deficiency. In the 16- and 24-orbital active spaces (Fig.~\ref{fig:active_space}c,d), nearly all of the Ni $3d$ $e_{g}$- and 3-band O $2p$-derived bands near the Fermi level are included. This corresponds to the standard chemical choice of a complete active space, which spans the valence orbitals involved in bonding. (We note also that meta-L\"owdin, which shows the largest variation of the mass enhancement, is also the scheme whose 16-orbital active space contains, in total, the least Ni $3d$ $e_{g}$ and 3-band O $2p$ character, regardless of which of the other three localization schemes is used to define the orbital character. See Table~\ref{table:orbital_character} where IAO is used as the reference orbital.) 
One practical difference from downfolding is then that the active space can be chosen automatically from the embedding problem and can be enlarged until the results no longer change, whereas enlarging the correlated space of a downfolded model requires constructing a new model Hamiltonian and determining new interaction parameters.

\section{Discussion}
In this work, motivated by the study of Ref.~\cite{karp_dependence_2021} on localization dependence in DFT+DMFT, we have examined the localization dependence of full-cell $GW$+DMFT in the infinite-layer nickelate LaNiO$_2$. Although the four localization schemes we considered produce noticeably different orbitals and band characters, the computed correlation contribution to the mass enhancement of the Ni $3d_{x^2-y^2}$-derived band varies by only 4--11\% across them. The localization dependence that does appear is controlled by the size and construction of the impurity solver's active space: it is large when the active space is small and derived using a less accurate method, and is largely removed once the active space contains the strongly correlated Ni $3d$ and O $2p$ degrees of freedom. Since the $G_0W_0$ starting point does not by itself remove the dependence, these observations are consistent with the view that much of the localization dependence in downfolded DMFT arises from the truncation of the correlated space and of the interaction, rather than from the choice of orbitals itself.
The present calculations do not settle the physical question of the strength of correlation in the infinite-layer nickelates. However, they suggest that, once the correlated space is not truncated to a low-energy model, the choice of localized orbitals need not be a significant source of uncertainty.

The promise of full-cell $GW$+DMFT is that many traditional uncertainties in the DFT+DMFT workflow are eliminated by construction. However, for practical calculations, other compromises are necessary, such as a much larger bath than in downfolded DMFT, whose discretization introduces an additional dependence on the setup, and the truncation of the impurity problem to an active space for the many-body solver. Our results suggest that these approximations can be controlled in realistic materials calculations, so that the localization dependence seen in standard DFT+DMFT is largely absent in practice. More broadly, the same considerations apply to other correlated materials where, as in the nickelates, there is no single obvious choice of correlated orbitals.

\section{Acknowledgements}
T.Z. was supported by the National Science Foundation under Grant No. CHE-2337991. L.P., H.Z., and G.K.C. were supported by the US DOE, Office of Science, under grant No. DE-SC0018140.

\appendix
\setcounter{figure}{0}
\setcounter{table}{0}
\renewcommand{\thefigure}{A\arabic{figure}}
\renewcommand{\thetable}{A\arabic{table}}
\section{Localization schemes} \label{app:loc}
\textit{Meta-L\"owdin.} Within each subspace (core, valence, virtual) spanned by pre-orthogonalized atomic orbitals $|\phi_\mu\rangle = \sum_p |\phi_p\rangle C_{p\mu}$, the L\"owdin orbitals are $|\phi_i\rangle = \sum_p |\phi_p\rangle C'_{pi}$, with
\begin{equation}\label{eq:orth}
    C' = C (C^\dagger S C)^{-1/2}
\end{equation}
where $S$ is the overlap matrix.
Within each subspace, these are the orthogonal orbitals closest to the original atomic orbitals in the least-squares sense.

\textit{IAO.} Given a minimal basis $\{|\tilde{\rho}\rangle\}$ of free-atom orbitals and a mean-field calculation in a larger basis $\{|\rho\rangle\}$ with occupied orbitals $|p\rangle$, we define the projectors $O = \sum_p |p\rangle \langle p |$ and $\tilde{O} = \sum_{\tilde{p}} |\tilde{p}\rangle \langle \tilde{p} |$, where the depolarized orbitals
\begin{equation}
    \{|\tilde{p}\rangle\} = \mathrm{orth}\Big\{\sum_{ij\tilde{k}\tilde{l}} |\rho_{i}\rangle [S^{-1}]_{ij}\langle \rho_j| \tilde{\rho}_{\tilde{k}}\rangle [\tilde{S}^{-1}]_{\tilde{k} \tilde{l}}\langle \tilde{\rho}_{\tilde{l}}|p\rangle\Big\}
\end{equation}
are the occupied orbitals projected onto the minimal basis and back. Here $S$ and $\tilde{S}$ are the overlap matrices of the large and minimal bases, and orth denotes the orthogonalization of Eq.~\eqref{eq:orth}. The IAOs are then
\begin{equation}
    |\mu_{\tilde{k}}\rangle = \mathrm{orth}\Big\{\left[O\tilde{O} + (1-O)(1-\tilde{O})\right] \sum_{ij} |\rho_i\rangle [S^{-1}]_{ij} \langle\rho_j|\tilde{\rho}_{\tilde{k}}\rangle\Big\},
\end{equation}
whose span includes the full occupied space. The remaining virtual space is spanned by PAOs,
\begin{equation}
    \{|\nu_i \rangle\} = \mathrm{orth}\Big\{\Big(1-\sum_\mu |\mu \rangle \langle \mu |\Big)|\rho_{i}\rangle \Big\},
\end{equation}
where $i$ runs over the basis functions whose atomic orbital labels are not contained in the minimal basis.

\textit{MLWF and SLWF.} The lowest 12 bands are treated as core. MLWF minimizes the total spread $\Omega = \sum_i (\langle r^2\rangle_i - \langle \mathbf{r}\rangle_i^2)$ over all twelve Wannier functions on an equal footing, while SLWF minimizes it only over the five Ni $3d$ orbitals.

\section{Impurity electron population in small $G_0W_0$-derived active spaces} \label{app_Nelec}
\begin{figure}[htb!]
    \centering
    \includegraphics[width=0.5\columnwidth]{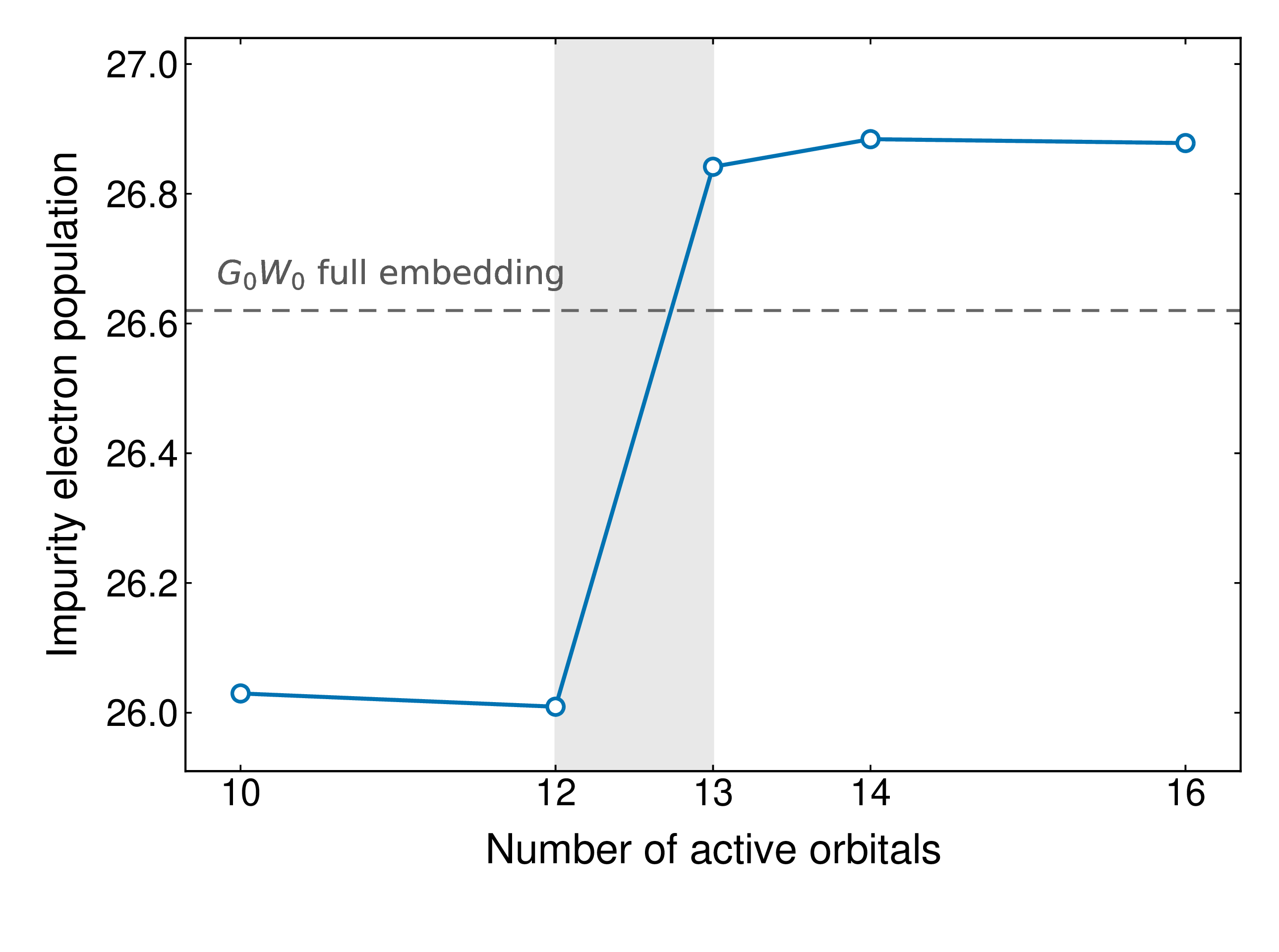}
    \caption{In the MLWF calculations, the total number of electrons in all impurity orbitals (excluding frozen cores) calculated by combining the DMRG density matrix within the active space with $G_0W_0$ density matrix outside the active space, plotted as a function of active-space sizes. All active spaces are derived from the $G_0W_0$ density matrix. The 10-, 12-, 13-, 14-, and 16-orbital spaces contain 10, 12, 12, 14, and 16 electrons, respectively. The 13-orbital active space is obtained by adding the 7$^\mathrm{th}$ most fractionally occupied virtual orbital to the 12-orbital active space. The dashed grey line indicates the impurity electron population calculated using $G_0W_0$ in the full embedding space.}
    \label{fig:MLWF_Nelec}
\end{figure}

Figure~\ref{fig:MLWF_Nelec} illustrates the issue associated with a small active space derived from the $G_0W_0$ density matrix in the MLWF calculations. When the active space excludes the 7$^\mathrm{th}$ most fractionally occupied virtual orbital, the higher-level DMRG calculations converge to a charge configuration whose impurity electron population exhibits a significant finite-size error. As a result, the dynamical DMRG calculation in the small 10-orbital active space directly derived from the $G_0W_0$ density matrix yields an unphysically large mass enhancement (Table~\ref{table:Z}). The same behavior is observed for the SLWF calculation.

\section{Localization dependence of active-space orbital character}
Table~\ref{table:orbital_character} shows that the 16-orbital active space in the meta-L\"owdin calculations contains the least fraction of the Ni $3d_{x^2-y^2}$ and the 3-band O $2p$ orbitals (defined using IAO).
\begin{table}[htb!]
    \centering
    \caption{Orbital character of the 16-orbital active space in full-cell DMFT calculations using different localization schemes. Ni $3d_{x^2-y^2}$, Ni $3d_{z^2}$, ``O $2p$ 3-band'', and ``O $2p$ other'' orbital characters are defined using IAO.}
    \label{table:orbital_character}
    \setlength{\tabcolsep}{12pt}
    \begin{tabular}{lcccc}
        \toprule
        Localization scheme
        & Ni $3d_{x^2-y^2}$
        & Ni $3d_{z^2}$
        & O $2p$ 3-band
        & O $2p$ other\\
        \midrule
        MLWF   & 92.90\% & 93.46\% & 81.68\% & 10.35\%  \\
        SLWF   & 91.91\% & 93.62\% & 80.60\% & 12.63\%  \\
        IAO    & 94.43\% & 88.09\% & 82.40\% & 82.96\% \\
        L\"owdin & 88.25\% & 90.96\% & 70.87\%
                 & 56.85\% \\
        \bottomrule
    \end{tabular}
\end{table}
\clearpage
\bibliography{reference}

@article{lee2004infinite,
  title={Infinite-layer {LaNiO$_2$}: {Ni$^{1+}$} is not {Cu$^{2+}$}},
  author={Lee, K-W and Pickett, WE},
  journal={Physical Review B},
  volume={70},
  number={16},
  pages={165109},
  year={2004},
  publisher={APS}
}

@article{anisimov2005full,
  title={Full orbital calculation scheme for materials with strongly correlated electrons},
  author={Anisimov, VI and Kondakov, DE and Kozhevnikov, AV and Nekrasov, IA and Pchelkina, ZV and Allen, JW and Mo, S-K and Kim, H-D and Metcalf, P and Suga, S and others},
  journal={Physical Review B},
  volume={71},
  number={12},
  pages={125119},
  year={2005},
  publisher={APS}
}

@article{amadon2008plane,
  title={Plane-wave based electronic structure calculations for correlated materials using dynamical mean-field theory and projected local orbitals},
  author={Amadon, B and Lechermann, F and Georges, A and Jollet, F and Wehling, TO and Lichtenstein, AI},
  journal={Physical Review B},
  volume={77},
  number={20},
  pages={205112},
  year={2008},
  publisher={APS}
}

@article{aichhorn2009dynamical,
  title={Dynamical mean-field theory within an augmented plane-wave framework: Assessing electronic correlations in the iron pnictide LaFeAsO},
  author={Aichhorn, Markus and Pourovskii, Leonid and Vildosola, Veronica and Ferrero, Michel and Parcollet, Olivier and Miyake, Takashi and Georges, Antoine and Biermann, Silke},
  journal={Physical Review B},
  volume={80},
  number={8},
  pages={085101},
  year={2009},
  publisher={APS}
}

@article{marzari1997maximally,
  title={Maximally localized generalized Wannier functions for composite energy bands},
  author={Marzari, Nicola and Vanderbilt, David},
  journal={Physical Review B},
  volume={56},
  number={20},
  pages={12847},
  year={1997},
  publisher={APS}
}

@article{souza2001maximally,
  title={Maximally localized Wannier functions for entangled energy bands},
  author={Souza, Ivo and Marzari, Nicola and Vanderbilt, David},
  journal={Physical Review B},
  volume={65},
  number={3},
  pages={035109},
  year={2001},
  publisher={APS}
}

@article{wang2014selectively,
  title={Selectively localized Wannier functions},
  author={Wang, Runzhi and Lazar, Emanuel A and Park, Hyowon and Millis, Andrew J and Marianetti, Chris A},
  journal={Physical Review B},
  volume={90},
  number={16},
  pages={165125},
  year={2014},
  publisher={APS}
}

@article{white1992density,
  title={Density matrix formulation for quantum renormalization groups},
  author={White, Steven R},
  journal={Physical Review Letters},
  volume={69},
  number={19},
  pages={2863},
  year={1992},
  publisher={APS}
}

@article{zhai2023block2,
  title={Block2: A comprehensive open source framework to develop and apply state-of-the-art DMRG algorithms in electronic structure and beyond},
  author={Zhai, Huanchen and Larsson, Henrik R and Lee, Seunghoon and Cui, Zhi-Hao and Zhu, Tianyu and Sun, Chong and Peng, Linqing and Peng, Ruojing and Liao, Ke and T{\"o}lle, Johannes and others},
  journal={The Journal of Chemical Physics},
  volume={159},
  pages={234801},
  number={23},
  year={2023},
  publisher={AIP Publishing}
}

@article{sun2014exact,
  title={Exact and optimal quantum mechanics/molecular mechanics boundaries},
  author={Sun, Qiming and Chan, Garnet Kin-Lic},
  journal={Journal of Chemical Theory and Computation},
  volume={10},
  number={9},
  pages={3784--3790},
  year={2014},
  publisher={ACS Publications}
}

@article{sun2026python,
  title={The Python simulations of chemistry framework: 10 years of an open-source quantum chemistry project},
  author={Sun, Qiming and Hermes, Matthew R and Wu, Xiaojie and Zhai, Huanchen and Zhang, Xing and Ahmed, Abdelrahman M and Aucar, Juan Jos{\'e} and Backhouse, Oliver J and Banerjee, Samragni and Bao, Peng and others},
  journal={The Journal of Chemical Physics},
  volume={165},
  pages={102502},
  number={10},
  year={2026},
  publisher={AIP Publishing}
}

@article{aryasetiawan2004frequency,
  title={Frequency-dependent local interactions and low-energy effective models from electronic structure calculations},
  author={Aryasetiawan, Ferdi and Imada, Masatoshi and Georges, Antoine and Kotliar, Gabriel and Biermann, Silke and Lichtenstein, Alexander I},
  journal={Physical Review B—Condensed Matter and Materials Physics},
  volume={70},
  number={19},
  pages={195104},
  year={2004},
  publisher={APS}
}

@article{pizzi2020wannier90,
  title={Wannier90 as a community code: new features and applications},
  author={Pizzi, Giovanni and Vitale, Valerio and Arita, Ryotaro and Bl{\"u}gel, Stefan and Freimuth, Frank and G{\'e}ranton, Guillaume and Gibertini, Marco and Gresch, Dominik and Johnson, Charles and Koretsune, Takashi and others},
  journal={Journal of Physics: Condensed Matter},
  volume={32},
  number={16},
  pages={165902},
  year={2020},
  publisher={IOP Publishing}
}

@article{zhu2019coupled,
  title={Coupled-cluster impurity solvers for dynamical mean-field theory},
  author={Zhu, Tianyu and Jim{\'e}nez-Hoyos, Carlos A and McClain, James and Berkelbach, Timothy C and Chan, Garnet Kin-Lic},
  journal={Physical Review B},
  volume={100},
  number={11},
  pages={115154},
  year={2019},
  publisher={APS}
}

@article{cui2020efficient,
  title={Efficient implementation of ab initio quantum embedding in periodic systems: Density matrix embedding theory},
  author={Cui, Zhi-Hao and Zhu, Tianyu and Chan, Garnet Kin-Lic},
  journal={Journal of Chemical Theory and Computation},
  volume={16},
  number={1},
  pages={119--129},
  year={2020},
  publisher={ACS Publications}
}

@article{boughton1993comparison,
  title={Comparison of the boys and Pipek--Mezey localizations in the local correlation approach and automatic virtual basis selection},
  author={Boughton, James W and Pulay, Peter},
  journal={Journal of computational chemistry},
  volume={14},
  number={6},
  pages={736--740},
  year={1993},
  publisher={Wiley Online Library}
}

@article{karp_dependence_2021,
	title = {Dependence of {DFT} + {DMFT} results on the construction of the correlated orbitals},
	volume = {103},
	issn = {2469-9950, 2469-9969},
	url = {https://link.aps.org/doi/10.1103/PhysRevB.103.195101},
	doi = {10.1103/PhysRevB.103.195101},
	language = {en},
	number = {19},
	urldate = {2025-06-09},
	journal = {Physical Review B},
	author = {Karp, Jonathan and Hampel, Alexander and Millis, Andrew J.},
	month = may,
	year = {2021},
	pages = {195101},
}

@article{chang2024downfolding,
  title={Downfolding from ab initio to interacting model Hamiltonians: comprehensive analysis and benchmarking of the DFT+ cRPA approach},
  author={Chang, Yueqing and van Loon, Erik GCP and Eskridge, Brandon and Busemeyer, Brian and Morales, Miguel A and Dreyer, Cyrus E and Millis, Andrew J and Zhang, Shiwei and Wehling, Tim O and Wagner, Lucas K and others},
  journal={npj Computational Materials},
  volume={10},
  number={1},
  pages={129},
  year={2024},
  publisher={Nature Publishing Group UK London}
}

@article{zhu2021ab,
  title={Ab initio full cell GW+ DMFT for correlated materials},
  author={Zhu, Tianyu and Chan, Garnet Kin-Lic},
  journal={Physical Review X},
  volume={11},
  number={2},
  pages={021006},
  year={2021},
  publisher={APS}
}

@article{zhu2021all,
  title={All-electron Gaussian-based G 0 W 0 for valence and core excitation energies of periodic systems},
  author={Zhu, Tianyu and Chan, Garnet Kin-Lic},
  journal={Journal of Chemical Theory and Computation},
  volume={17},
  number={2},
  pages={727--741},
  year={2021},
  publisher={ACS Publications}
}

@article{zhu2019efficient,
  title={Efficient formulation of ab initio quantum embedding in periodic systems: Dynamical mean-field theory},
  author={Zhu, Tianyu and Cui, Zhi-Hao and Chan, Garnet Kin-Lic},
  journal={Journal of Chemical Theory and Computation},
  volume={16},
  number={1},
  pages={141--153},
  year={2020},
  publisher={ACS Publications}
}

@article{laughon2022periodic,
  title={Periodic coupled-cluster Green’s function for photoemission spectra of realistic solids},
  author={Laughon, Katelyn and Yu, Jason M and Zhu, Tianyu},
  journal={The Journal of Physical Chemistry Letters},
  volume={13},
  number={39},
  pages={9122--9128},
  year={2022},
  publisher={ACS Publications}
}

@article{higashi2021core,
  title={Core-level x-ray spectroscopy of infinite-layer nickelate: LDA+ DMFT study},
  author={Higashi, Keisuke and Winder, Mathias and Kune{\v{s}}, Jan and Hariki, Atsushi},
  journal={Physical Review X},
  volume={11},
  number={4},
  pages={041009},
  year={2021},
  publisher={APS}
}

@article{georges1992hubbard,
  title={Hubbard model in infinite dimensions},
  author={Georges, Antoine and Kotliar, Gabriel},
  journal={Physical Review B},
  volume={45},
  number={12},
  pages={6479},
  year={1992},
  publisher={APS}
}

@article{georges1996dynamical,
  title={Dynamical mean-field theory of strongly correlated fermion systems and the limit of infinite dimensions},
  author={Georges, Antoine and Kotliar, Gabriel and Krauth, Werner and Rozenberg, Marcelo J},
  journal={Reviews of Modern Physics},
  volume={68},
  number={1},
  pages={13},
  year={1996},
  publisher={APS}
}

@article{kotliar2001cellular,
  title={Cellular dynamical mean field approach to strongly correlated systems},
  author={Kotliar, Gabriel and Savrasov, Sergej Y and P{\'a}lsson, Gunnar and Biroli, Giulio},
  journal={Physical Review Letters},
  volume={87},
  number={18},
  pages={186401},
  year={2001},
  publisher={APS}
}

@article{maier2005quantum,
  title={Quantum cluster theories},
  author={Maier, Thomas and Jarrell, Mark and Pruschke, Thomas and Hettler, Matthias H},
  journal={Reviews of Modern Physics},
  volume={77},
  number={3},
  pages={1027--1080},
  year={2005},
  publisher={APS}
}

@article{hettler2000dynamical,
  title={Dynamical cluster approximation: Nonlocal dynamics of correlated electron systems},
  author={Hettler, Mattias H and Mukherjee, M and Jarrell, Mark and Krishnamurthy, Hulikal R},
  journal={Physical Review B},
  volume={61},
  number={19},
  pages={12739},
  year={2000},
  publisher={APS}
}

@article{lichtenstein2000antiferromagnetism,
  title={Antiferromagnetism and d-wave superconductivity in cuprates: A cluster dynamical mean-field theory},
  author={Lichtenstein, AI and Katsnelson, MI},
  journal={Physical Review B},
  volume={62},
  number={14},
  pages={R9283},
  year={2000},
  publisher={APS}
}

@article{botana2020similarities,
  title={Similarities and differences between LaNiO 2 and CaCuO 2 and implications for superconductivity},
  author={Botana, Antia S and Norman, Michael R},
  journal={Physical Review X},
  volume={10},
  number={1},
  pages={011024},
  year={2020},
  publisher={APS}
}

@article{karp2020many,
  title={Many-body electronic structure of NdNiO 2 and CaCuO 2},
  author={Karp, Jonathan and Botana, Antia S and Norman, Michael R and Park, Hyowon and Zingl, Manuel and Millis, Andrew},
  journal={Physical Review X},
  volume={10},
  number={2},
  pages={021061},
  year={2020},
  publisher={APS}
}

@article{nomura2019formation,
  title={Formation of a two-dimensional single-component correlated electron system and band engineering in the nickelate superconductor NdNiO 2},
  author={Nomura, Yusuke and Hirayama, Motoaki and Tadano, Terumasa and Yoshimoto, Yoshihide and Nakamura, Kazuma and Arita, Ryotaro},
  journal={Physical Review B},
  volume={100},
  number={20},
  pages={205138},
  year={2019},
  publisher={APS}
}

@article{hepting2020electronic,
  title={Electronic structure of the parent compound of superconducting infinite-layer nickelates},
  author={Hepting, Matthias and Li, Danfeng and Jia, CJ and Lu, Haiyu and Paris, E and Tseng, Y and Feng, X and Osada, M and Been, E and Hikita, Y and others},
  journal={Nature Materials},
  volume={19},
  number={4},
  pages={381--385},
  year={2020},
  publisher={Nature Publishing Group UK London}
}

@article{wang2020hund,
  title={Hund's metal physics: From SrNiO 2 to LaNiO 2},
  author={Wang, Yilin and Kang, C-J and Miao, Hu and Kotliar, Gabriel},
  journal={Physical Review B},
  volume={102},
  number={16},
  pages={161118},
  year={2020},
  publisher={APS}
}

@article{haule2015exact,
  title={Exact double counting in combining the dynamical mean field theory and the density functional theory},
  author={Haule, Kristjan},
  journal={Physical Review Letters},
  volume={115},
  number={19},
  pages={196403},
  year={2015},
  publisher={APS}
}

@article{dunning1989gaussian,
  title={Gaussian basis sets for use in correlated molecular calculations. I. The atoms boron through neon and hydrogen},
  author={Dunning, Jr, Thom H},
  journal={The Journal of Chemical Physics},
  volume={90},
  number={2},
  pages={1007--1023},
  year={1989},
  publisher={American Institute of Physics}
}

@article{balabanov2005systematically,
  title={Systematically convergent basis sets for transition metals. I. All-electron correlation consistent basis sets for the 3d elements Sc--Zn},
  author={Balabanov, Nikolai B and Peterson, Kirk A},
  journal={The Journal of Chemical Physics},
  volume={123},
  number={6},
  pages={064107},
  year={2005},
  publisher={AIP Publishing}
}

@article{lu2019norm,
  title={Norm-conserving pseudopotentials and basis sets to explore lanthanide chemistry in complex environments},
  author={Lu, Jun-Bo and Cantu, David C and Nguyen, Manh-Thuong and Li, Jun and Glezakou, Vassiliki-Alexandra and Rousseau, Roger},
  journal={Journal of Chemical Theory and Computation},
  volume={15},
  number={11},
  pages={5987--5997},
  year={2019},
  publisher={ACS Publications}
}

@article{sakakibara2020model,
  title={Model construction and a possibility of cupratelike pairing in a new d 9 nickelate superconductor (Nd, Sr) NiO 2},
  author={Sakakibara, Hirofumi and Usui, Hidetomo and Suzuki, Katsuhiro and Kotani, Takao and Aoki, Hideo and Kuroki, Kazuhiko},
  journal={Physical Review Letters},
  volume={125},
  number={7},
  pages={077003},
  year={2020},
  publisher={APS}
}

@article{lechermann2022assessing,
  title={Assessing the correlated electronic structure of lanthanum nickelates},
  author={Lechermann, Frank},
  journal={Electronic Structure},
  volume={4},
  number={1},
  pages={015005},
  year={2022},
  publisher={IOP Publishing}
}

@article{lane2023competing,
  title={Competing incommensurate spin fluctuations and magnetic excitations in infinite-layer nickelate superconductors},
  author={Lane, Christopher and Zhang, Ruiqi and Barbiellini, Bernardo and Markiewicz, Robert S and Bansil, Arun and Sun, Jianwei and Zhu, Jian-Xin},
  journal={Communications Physics},
  volume={6},
  number={1},
  pages={90},
  year={2023},
  publisher={Nature Publishing Group UK London}
}

@article{si2020topotactic,
  title={Topotactic hydrogen in nickelate superconductors and akin infinite-layer oxides ABO 2},
  author={Si, Liang and Xiao, Wen and Kaufmann, Josef and Tomczak, Jan M and Lu, Yi and Zhong, Zhicheng and Held, Karsten},
  journal={Physical Review Letters},
  volume={124},
  number={16},
  pages={166402},
  year={2020},
  publisher={APS}
}

@article{li2019superconductivity,
  title={Superconductivity in an infinite-layer nickelate},
  author={Li, Danfeng and Lee, Kyuho and Wang, Bai Yang and Osada, Motoki and Crossley, Samuel and Lee, Hye Ryoung and Cui, Yi and Hikita, Yasuyuki and Hwang, Harold Y},
  journal={Nature},
  volume={572},
  number={7771},
  pages={624--627},
  year={2019},
  publisher={Nature Publishing Group UK London}
}

@article{osada2021nickelate,
  title={Nickelate superconductivity without rare-earth magnetism:(La, Sr) NiO2},
  author={Osada, Motoki and Wang, Bai Yang and Goodge, Berit H and Harvey, Shannon P and Lee, Kyuho and Li, Danfeng and Kourkoutis, Lena F and Hwang, Harold Y},
  journal={Advanced Materials},
  volume={33},
  number={45},
  pages={2104083},
  year={2021},
  publisher={Wiley Online Library}
}

@article{knizia2013intrinsic,
  title={Intrinsic atomic orbitals: An unbiased bridge between quantum theory and chemical concepts},
  author={Knizia, Gerald},
  journal={Journal of Chemical Theory and Computation},
  volume={9},
  number={11},
  pages={4834--4843},
  year={2013}
}

@article{zhu2025kondo,
  title={Toward an exact quantum many-body treatment of Kondo correlation in magnetic impurities},
  author={Zhu, Tianyu and Peng, Linqing and Zhai, Huanchen and Cui, Zhi-Hao and Chi, Runze and Chan, Garnet Kin-Lic},
  journal={Science},
  volume={393},
  number={6810},
  pages={522--526},
  year={2026},
  publisher={American Association for the Advancement of Science}
}
\end{document}